\documentclass{amsart}
\usepackage[T1]{fontenc}
\usepackage{amssymb, mathtools}
\DeclareMathOperator{\supp}{supp}
\usepackage[numbers,sort&compress]{natbib}
\usepackage[hidelinks]{hyperref}
\usepackage{tikz}
\usepackage{lipsum}
\usepackage[final]{microtype}
\theoremstyle{plain}
\newtheorem{theorem}{Theorem}[section]
\newtheorem{lemma}[theorem]{Lemma}
\newtheorem{proposition}[theorem]{Proposition}
\newtheorem{corollary}[theorem]{Corollary}

\theoremstyle{definition}
\newtheorem{definition}[theorem]{Definition}

\theoremstyle{remark}
\newtheorem{remark}[theorem]{Remark}

\title{A Sharp Threshold for Extremal Characteristic Gluing}
\author{Junwoo Lee}
\address{\small Department of Applied Mathematics and Theoretical Physics, University of Cambridge,
Wilberforce Road, Cambridge CB3 0WA, United Kingdom}
\email{jwl52@cam.ac.uk}
\date{\today}
\begin{document}
\maketitle
\begin{abstract}
	Characteristic gluing to extremal Reissner--Nordström black holes has been an active area of research, particularly in connection with the third law of black hole mechanics. In this paper, we establish a sharp threshold for characteristic gluing in the spherically symmetric Einstein--Maxwell--charged Klein--Gordon system. We prove that characteristic gluing from a prescribed sphere in the Schwarzschild exterior to the horizon of an extremal Reissner--Nordström black hole is possible at every finite order of regularity if and only if \( (e^2-m^2)M^2>1/4 \), where \( M \) is the mass of the extremal black hole and \( e \) and \( m \) are the charge and mass parameters of the scalar field, respectively. This threshold agrees with the bound conjectured by Hod and Piran for dynamical formation of extremal black holes and coincides with the condition for violation of the Breitenlohner--Freedman bound in the near-horizon geometry of extremal Reissner--Nordström.
\end{abstract}
\section{Introduction}\label{sec:introduction}
In Israel's formulation of the third law of black hole mechanics~\cite{israel1986third}, a non-extremal black hole cannot become extremal in finite advanced time. Bardeen, Carter and Hawking~\cite{bardeen1973four} first stated the law. Kehle and Unger~\cite{kehle2022gravitational} recently disproved this formulation by constructing spherically symmetric solutions of arbitrarily high finite regularity arising from regular Cauchy data that first contain a Schwarzschild apparent horizon and later form an extremal Reissner--Nordstr\"om (eRN) black hole in finite time. They used characteristic gluing in an Einstein--Maxwell charged scalar field system (or Klein--Gordon system). The method was first developed by Aretakis, Czimek and Rodnianski~\cite{aretakis2023kerr, aretakis2024linear, aretakis2025characteristic} for the Einstein vacuum equations.

In the charged scalar field setting, characteristic gluing works by prescribing the scalar field satisfying the relevant equations of motion along a null hypersurface interpolating between two prescribed sets of sphere data. In particular, Kehle and Unger~\cite{kehle2022gravitational} disprove the third law of black hole mechanics by gluing in two stages, first from Minkowski to Schwarzschild and then from Schwarzschild to eRN. However, their proof requires the final eRN black hole to be sufficiently massive and the mass-to-charge ratio of the scalar field to be sufficiently small.

Subsequent numerical and analytical studies examined whether gluing is possible for smaller \( eM \) or larger \( m /e \), where \( e \) is the charge of the scalar field, \( M \) is the mass of the final eRN black hole and \( m \) is the mass parameter of the scalar field.
Gadioux, Reall and Santos~\cite{gadioux2025formation} discussed the Minkowski-to-eRN gluing problem, a special case of the Schwarzschild-to-eRN gluing, and investigated numerically how small \( eM \) and how large \( m /e \) can be.
In previous work~\cite{lee2026flexible}, we investigated the same problem and found gluing solutions with \( eM \) as low as \( 1.083 \) (\( C^0 \)) and \( m /e \) as high as \( 0.996 \) (\( C^2 \)). Interestingly, the latter value is close to the analytical bound \( m /e<1 \) obtained by Reall~\cite{reall2024third}.

On the analytical side, for the massless case, Schneider~\cite{schneider2026chargebound} proved that \( eM > 1 /3\) is necessary for a gluing solution to exist and that \( eM > \sqrt{(3+\sqrt{33}) /3} \) is sufficient for a \( C^0 \) gluing solution to exist.
Motivated by quantum-mechanical arguments, Hod and Piran~\cite{hod2026third} conjectured that Schneider's bound can be strengthened to \( eM \ge 1 /2 \), and subsequently~\cite{hod2026mass} conjectured that Reall's bound \( m /e<1 \) can be improved to a sharp bound \((e^2 - m^2)M^2 > 1 /4 \), for a dynamical collapse of a charged scalar field to an eRN black hole.

In this paper, we prove that the bound conjectured in~\cite{hod2026mass} is indeed sharp for the Schwarzschild-to-eRN gluing problem (Definitions~\ref{def:c0_sol} and~\ref{def:cn_sol}) with a scalar field of any finite regularity.
\begin{theorem}
	Let \(e>0\) and \(m\geq0\), and fix an initial sphere of radius \(r_0\) in the Schwarzschild exterior of mass \(m_0\) with \(0\leq 2m_0<r_0<M\) (see Section~\ref{sec:gluing_problem}).
	For each integer \(n\geq0\), a \(C^n\) Schwarzschild-to-eRN characteristic gluing solution exists if and only if \((e^2-m^2)M^2>1/4\).\label{thm:intro}
\end{theorem}
\begin{remark}\item[]
\begin{enumerate}
\item  The bound reduces to \( eM > 1 /2 \) for a massless (\( m = 0 \)) scalar field. 
\item The problem reduces to the Minkowski-to-eRN gluing problem when \( m_0 = 0 \).
\end{enumerate}
\end{remark}
The threshold is independent of the regularity \(n\) and has a natural interpretation in the near-horizon geometry of eRN, which is \(\mathrm{AdS}_2\times S^2\), with both factors having curvature radius \(M\). There, the background electric field shifts the effective mass parameter of a spherically symmetric charged scalar field to \(m_{\mathrm{eff}}^2=m^2-e^2\), and the Breitenlohner--Freedman bound~\cite{breitenlohner1982stability}, \(m_{\mathrm{eff}}^2M^2\geq-1/4\), is violated precisely when \((e^2-m^2)M^2>1/4\). This violation has been associated with spontaneous pair production in \(\mathrm{AdS}_2\) by Pioline and Troost~\cite{pioline2005schwinger} and in the near-horizon geometry of eRN by Chen et al.~\cite{chen2012spontaneous}, in accordance with the quantum-mechanical motivation of Hod and Piran~\cite{hod2026mass}. Our proof is purely classical and does not rely on this correspondence, although the same geometry arises in the limiting solution in Section~\ref{sec:limiting_solution}.

This paper is organised as follows. In Section~\ref{sec:gluing_problem}, we introduce and define the characteristic gluing problem. In Section~\ref{sec:necessity}, we prove the necessity part of Theorem~\ref{thm:intro} (Theorem~\ref{thm:necessity}), and also provide an improved profile-dependent bound. In Section~\ref{sec:sufficiency}, we first prove the sufficiency part of Theorem~\ref{thm:intro} for a \( C^0 \) gluing solution (Theorem~\ref{thm:su_c0}), and then extend it to solutions of higher regularity (Theorem~\ref{thm:su_cn}).
\subsection{Notation and Conventions}
In this paper, we use subscripts to denote derivatives and a prime to denote differentiation with respect to \(V\), e.g.\ \( r_U=\partial_Ur \) and \( r'=\partial_Vr \). We write \( f\sim g \) if \( f/g \to 1 \) in the relevant limit, and \( f\asymp g \) if \( C_1f \le g \le C_2f \) for some constants \( C_1,C_2>0 \). We use the metric signature \( (-,+,+,+) \) and units \( \hbar=c=G=1 \).
\section{Stating the Gluing Problem}\label{sec:gluing_problem}
In this section, we follow the conventions of Kehle and Unger~\cite{kehle2022gravitational} and use the normalisation of Gadioux, Reall and Santos~\cite{gadioux2025formation} for the reduced equations with a massive scalar field.
\subsection{Equations of Motion}
Let \(\Phi\) be a complex scalar field of mass \(m\) and charge \(e\), and let \(A_a\) be the electromagnetic potential. With \(\nabla_a\) the Levi-Civita connection of \(g_{ab}\), we define the electromagnetic field tensor \(F_{ab}=2\nabla_{[a}A_{b]}\) and the gauge-covariant derivative \(D_a=\nabla_a+ieA_a\). In abstract index notation, the Einstein--Maxwell--Klein--Gordon equations with vanishing cosmological constant are~\cite{kehle2022gravitational,gadioux2025formation}
\begin{equation}\label{eq:emkg}
	\begin{aligned}
		R_{ab}          & = 2\left(F_{ac}F_b{}^c-\frac14 g_{ab}F_{cd}F^{cd}\right)
		+2\Re\left(D_a\Phi\,\overline{D_b\Phi}\right)+m^2g_{ab}|\Phi|^2,           \\
		\nabla^a F_{ab} & = e\Im\left(\overline{\Phi}\,D_b\Phi\right),             \\
		D^aD_a\Phi      & = m^2\Phi.
	\end{aligned}
\end{equation}
We restrict our attention to spherically symmetric spacetimes and then pick ingoing and outgoing null coordinates \( V \) and \( U \) such that the metric takes the form
\[ds^2=-\Omega^2(U,V)dUdV+r^2(U,V)d\Omega_2^2\]
where \(\Omega\) is a conformal factor and \(r\) is the area radius. The electromagnetic gauge freedom allows us to set \(A_V=0\), so that \(A=A_U(U,V)dU\),
\[F=\frac{Q\Omega^2}{2r^2}dU\wedge dV,\]
\(D_U=\partial_U+i e A_U\) and \( D_V=\partial_V\), with \(Q=Q(U,V)\) defined as the charge enclosed by the 2-sphere.
In these coordinates, with the gauge choice \(A_V=0\), the equations of motion~\eqref{eq:emkg} are equivalent to the following system of equations.
\begin{align}
	\partial_V(r_V/\Omega^2) & = -\frac{r}{\Omega^2}|\Phi_V|^2, \label{eq:raychaudhuri}                                                                                       \\
	\partial_U(r_U/\Omega^2) & = -\frac{r}{\Omega^2}|D_U\Phi|^2,                                                                                     \\
	Q_V                      & = er^2\Im(\Phi\overline{\Phi_V}), \label{eq:Q_V}                                                                                               \\
	Q_U                      & = -er^2\Im(\Phi\overline{D_U\Phi}),                                                                                              \\
	\partial_V A_U           & = -\frac{Q\Omega^2}{2r^2}, \label{eq:A_UV}                                                                                                     \\
	r_{UV}                   & = -\frac{\Omega^2}{4r}-\frac{r_Vr_U}{r}+\frac{\Omega^2Q^2}{4r^3}+\frac{m^2\Omega^2r|\Phi|^2}4, \label{eq:r_UV}                                 \\
	(\log\Omega^2)_{UV}      & = \frac{\Omega^2}{2 r^2}+\frac{2 r_Ur_V}{r^2}-\frac{\Omega^2 Q^2}{r^4}-2 \Re\left(D_U \Phi \overline{\Phi_V}\right),          \\
	\Phi_{UV}                & = -\frac{\Phi_Ur_V+r_U\Phi_V}{r}+\frac{ie\Omega^2Q\Phi}{4r^2}-ie\frac{A_U\Phi r_V}{r}-ieA_U\Phi_V-\frac{m^2\Omega^2\Phi}{4}. \label{eq:Phi_UV}
\end{align}
\subsection{The Characteristic Gluing Problem}\label{sec:cg}
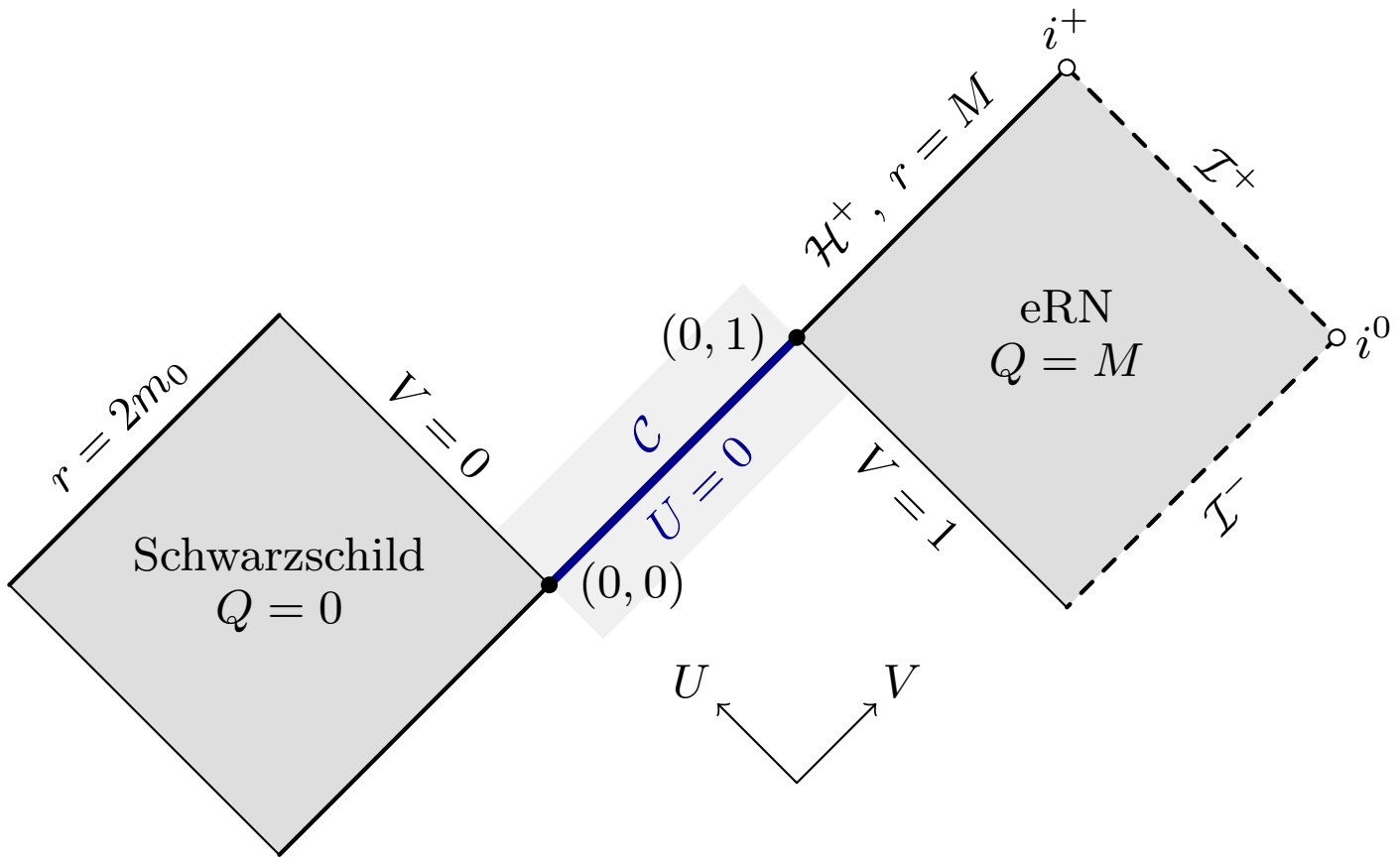
\begin{figure}[!htbp]
	\centering
	\begin{tikzpicture}[font=\small, line join=round, line cap=round]
  \coordinate (initial) at (0,0);
  \coordinate (final) at (1.65,1.65);
  \coordinate (past) at (-1.8,-1.8);
  \coordinate (future) at (3.45,3.45);
  \coordinate (spatial) at (5.25,1.65);

  \fill[black!6] (-.36,.36) -- (1.29,2.01) -- (2.01,1.29) -- (.36,-.36) -- cycle;
  \draw[fill=black!13] (past) -- (-3.6,0) -- (-1.8,1.8)
    -- node[sloped,above] {$V=0$} (initial) -- cycle;
  \node[align=center] at (-1.8,0) {Schwarzschild\\[-1pt]$Q=0$};
  \draw[thick] (-3.6,0) -- node[sloped,above] {$r=2m_0$} (-1.8,1.8);
  \draw[thick] (past) -- (initial);

  \fill[black!13] (final) -- (future) -- (spatial) -- (3.45,-.15) -- cycle;
  \draw (final) -- node[sloped,below] {$V=1$} (3.45,-.15);
  \draw[thick] (final) -- node[sloped,above] {$\mathcal H^+,\ r=M$} (future);
  \draw[thick,dashed] (future) -- node[sloped,above] {$\mathcal I^+$}
    (spatial) -- node[sloped,below] {$\mathcal I^-$} (3.45,-.15);
  \node[above] at (future) {$i^+$};
  \node[right] at (spatial) {$i^0$};
  \node[align=center] at (3.45,1.65) {eRN\\[-1pt]$Q=M$};

  \draw[line width=1.6pt,blue!55!black] (initial)
    -- node[sloped,above] {$\mathcal C$} node[sloped,below] {$U=0$} (final);
  \fill (initial) circle (1.6pt) node[right=2pt] {$(0,0)$};
  \fill (final) circle (1.6pt) node[left=2pt] {$(0,1)$};
  \foreach \point in {future,spatial}
    \draw[fill=white] (\point) circle (1.5pt);
  \draw[->] (1.65,-1.32) -- ++(-.53,.53) node[above left,inner sep=1pt] {$U$};
  \draw[->] (1.65,-1.32) -- ++(.53,.53) node[above right,inner sep=1pt] {$V$};
\end{tikzpicture}
	\caption{Diagram of the gluing construction~\cite{kehle2022gravitational,gadioux2025formation}. The outgoing null segment \(\mathcal C\) runs from \(r(0)>2m_0\) in the Schwarzschild exterior to \(r(1)=M\) on the eRN horizon. The endpoints are labelled by \((U,V)\).}
	\label{fig:penrose-gluing}
\end{figure}

Figure~\ref{fig:penrose-gluing} shows the characteristic gluing of a sphere in the Schwarzschild exterior of mass \(m_0\) to a sphere on the horizon of an extremal Reissner--Nordstr\"om black hole of mass \(M\).
We glue along the outgoing null segment \(\mathcal C=\{U=0,\ 0\leq V\leq1\}\). Along \(\mathcal C\), we write the fields and their derivatives as functions of \(V\) alone.
We choose a gauge such that \(\Omega=1\) along \(\mathcal C\)~\cite{gadioux2025formation}.
Given a scalar field profile \(\Phi(V)\) and the Schwarzschild initial data at \(V=0\), we determine the remaining characteristic data and their transverse derivatives by integrating the equations of motion along \(\mathcal C\), provided that \(r>0\).
The gluing problem therefore reduces to finding a scalar field profile such that the data at \(V=1\) are gauge-equivalent to those on an eRN horizon. At \(V=0\), we require \(r(0)=r_0\), \(Q(0)=0\) and \(-4r_U(0)r_V(0)=f_0\), where \(f_0=1-2m_0/r_0\). At \(V=1\), we require \(r(1)=Q(1)=M\) and \(r_V(1)=0\). For \(C^n\) gluing, we further impose
\[
	\partial_U^j\Phi(0)=\partial_V^j\Phi(0)=\partial_U^j\Phi(1)=\partial_V^j\Phi(1)=0
\]
for \(j=0,\ldots,n\). These conditions, together with \(r_U(1)<0\), suffice for the required matching up to gauge, since the remaining derivatives are determined by the equations of motion and the residual gauge freedoms (see Proposition~2 of~\cite{gadioux2025formation}).

Throughout \(\mathcal{C}\), we impose the admissibility conditions \(\inf_{\mathcal{C}}r>0\) and \(\sup_{\mathcal{C}}r_U<0\) (the \emph{antitrapping condition}), ensuring that the characteristic equations remain well-defined and that the ingoing null expansion remains strictly negative.\footnote{See~\cite{kehle2022gravitational} for a more detailed treatment (although it discusses a massless charged scalar field system).}

Throughout this paper, we fix \(m_0\), \(r_0\) and \(M\).
\begin{remark}
	The parameters \( m_0 \) and \( r_0 \) must satisfy the inequality \( 0\le 2m_0<r_0<M \). \( 2m_0<r_0 \) ensures that the initial sphere is outside the Schwarzschild horizon, and \( r_0<M \) follows from Equation~\eqref{eq:raychaudhuri}.\label{rmk:init_ranges}
\end{remark}
\subsection{Dimensionless Formulation}
Taking \(V\) to be dimensionless, we set \(x=r/M\), \(q=Q/M\), \(\epsilon=eM\) and \(\mu=mM\).
We also rescale the metric, transverse coordinate and electromagnetic potential by setting \(\bar g=g/M^2\), \(\bar U=U/M^2\) and \(\bar A=A/M\).
Then \(\bar g=-\Omega^2\,d\bar U\,dV+x^2d\Omega_2^2\) and \(\bar A_{\bar U}=M A_U\).
In these variables, Equations~\eqref{eq:raychaudhuri}--\eqref{eq:Phi_UV} retain their form with \(r,Q,e,m\) replaced by \(x,q,\epsilon,\mu\), respectively. We henceforth omit the bars.

Along \(\mathcal C\), where \(\Omega=1\), Equations~\eqref{eq:raychaudhuri} and~\eqref{eq:Q_V} become
\begin{align}
	x'' & =-x|\Phi'|^2, \label{eq:x''}                          \\
	q'  & =\epsilon x^2\Im(\Phi\overline{\Phi'}), \label{eq:q'}
\end{align}
respectively, with boundary conditions \( x(1)=q(1)=1 \), \( x'(1)=0 \) and \( q(0)=0 \).

Define \(S=-4xx_U\). Since \(x>0\), the antitrapping condition \(x_U<0\) is equivalent to \(S>0\) along \(\mathcal C\).
By Equation~\eqref{eq:r_UV},
\[
	S'=-4x_Ux_V-4xx_{UV}=1-\frac{q^2}{x^2}-\mu^2x^2|\Phi|^2.
\]
Hence,
\begin{equation}
	S(V)=S(0)+\int_0^V\left(1-\frac{q(t)^2}{x(t)^2}-\mu^2x(t)^2|\Phi(t)|^2\right)dt.\label{eq:S}
\end{equation}
Write \( a\coloneq x(0)\in(0,1) \) (Remark~\ref{rmk:init_ranges}). We formally define the gluing solution explained in Section~\ref{sec:cg} and~\cite{kehle2022gravitational, gadioux2025formation}, using dimensionless variables and \( S \).
\begin{definition}
	A triplet \( (\Phi,\epsilon ,\mu ) \), where \( \Phi\in H_0^1((0,1);\mathbb{C}) \), \( \epsilon >0 \) and \( \mu \ge 0 \), is a \emph{\( C^0 \) gluing solution} if there exist \( x\in W^{2,1}(0,1) \) and \( q\in H^1(0,1) \) satisfying Equations~\eqref{eq:x''} and~\eqref{eq:q'} almost everywhere with the boundary conditions \( x(0)=a\in(2m_0/M,1),\ x(1)=q(1)=1 \), \( x'(1)=0 \) and \( q(0)=0,\ x'(0)S(0)=a-2m_0/M \), and the \emph{admissibility conditions} \( x(V)>0 \) and \( S(V) > 0\) for all \( V\in[0,1] \).\label{def:c0_sol}
\end{definition}
\begin{remark}
	From Equation~\eqref{eq:x''}, \( x' \) is decreasing with \( x'(1) =0\) for an admissible solution. Hence, \( x \) is increasing and
	\[
		\frac{x'(0)}a = \frac 1a\int_0^1 x|\Phi'|^2dV\geq \int_0^1 |\Phi'|^2dV.
	\]
	So \( \Phi'\in L^2(0,1) \). This motivates the requirement that \( \Phi\in H_0^1((0,1);\mathbb{C}) \) in the definition of a \( C^0 \) gluing solution. The regularities of \( x \) and \( q \) then follow. Since \( x''\in L^1(0,1) \), \( W^{2,1} \) is the natural space for \( x \). Similarly, since \( q'\in L^2(0,1) \) (Equation~\eqref{eq:q'}), \( H^1 \) is the natural space for \( q \).
\end{remark}
\begin{definition}
	Let \( n\ge 1 \). A \( C^0 \) gluing solution \( (\Phi,\epsilon ,\mu ) \) is a \emph{\( C^n \) gluing solution} if \( \Phi\in C^n([0,1];\mathbb{C}) \), and furthermore \( \partial_V^j\Phi(0)=\partial_U^j\Phi(0)=\partial_U^j\Phi(1)=\partial_V^j\Phi(1)=0 \) for all \( j=1,\ldots,n \), where the derivatives are calculated from the equations of motion.\label{def:cn_sol}
\end{definition}
\begin{remark}
	The initial endpoint condition \( \partial_U^j\Phi(0)=0 \) follows from the Schwarzschild initial data.
\end{remark}
\begin{remark}
	More generally, a \( C^0 \) or \( C^n \) gluing solution on an interval \( [V_-,V_+] \)
	is defined analogously by replacing the domain \([0,1]\) with \([V_-,V_+]\) and evaluating the initial and terminal conditions at \(V_-\) and \(V_+\), respectively. In particular,
	\[
		S(V)=\frac{af_0}{x'(V_-)}+\int_{V_-}^V\left(1-\frac{q^2}{x^2}-\mu^2x^2|\Phi|^2\right)dt.
	\]\label{rmk:gluing_interval}
\end{remark}
Reparametrisation of the affine parameter \( V \) allows varying the gluing interval \( [V_-,V_+] \) without changing the solution (Remark~\ref{rmk:gluing_interval}). This is particularly useful for constructing a solution on a more convenient interval and then rescaling it to the desired interval \( [0,1] \) (Lemma~\ref{lem:affine_rescaling}).
\begin{lemma}
	Let \(n\geq0\). The matching and admissibility conditions for a \(C^n\) gluing solution are invariant under the affine transformation \( (U,V)\mapsto (c^{-1}U, cV+d) \)
	where \(c>0\) and \(d\in\mathbb{R}\).\label{lem:affine_rescaling}
\end{lemma}
\begin{proof}
	Let \( \tilde{V}= cV+d \) and \( \tilde{U}=c^{-1}U \).
	Since \(d\tilde{U}\,d\tilde{V}=dU\,dV\), the gauge condition \(\Omega|_{\mathcal{C}}=1\) is preserved. Moreover, since \(\partial_{\tilde{V}}=c^{-1}\partial_V\) and \(\partial_{\tilde{U}}=c\partial_U\), the characteristic equations, Sobolev regularities and the vanishing of the endpoint derivatives are preserved. The radius and charge are unchanged at corresponding points, while \(\tilde{S}=cS\). Since \(c>0\), the admissibility conditions are preserved. Finally, the initial Schwarzschild mass condition is preserved since \((\partial_{\tilde{V}}x)\tilde{S}=x'S=af_0\) at the initial endpoint.
\end{proof}
\section{Necessity of the Bound}\label{sec:necessity}
We establish the necessity of the condition \((e^2-m^2)M^2>1/4\) for \(C^0\) (and hence \(C^n\)) gluing and derive a stronger profile-dependent bound. The key idea is to introduce a quantity involving \( x \), \( q \) and \( \Phi \) whose evolution yields a monotonicity property when the bound is violated. This property is incompatible with the matching conditions at the Schwarzschild and eRN endpoints.
\begin{theorem}
	Let $(\Phi,\epsilon,\mu)$ be a $C^0$ gluing solution. Then
	\[
		\epsilon^2-\mu^2>
		\frac{\int_0^1 (|\Phi|^2/4+|\Phi|^4/16)\,dV}
		{\int_0^1 x^2|\Phi|^2\,dV}
		>\frac{1}{4}.
	\]\label{thm:necessity}
\end{theorem}
\begin{proof}
	Let \( V_0\in (0,1] \) be the first zero of \( x' \). Such a \( V_0 \) exists since \( x' \) is continuous and decreasing, with \( x'(1)=0 \) and \( x(0)<x(1) \). Then by Equations~\eqref{eq:x''} and~\eqref{eq:q'}, \( x(V)=q(V)=1 \) and \( \Phi(V)=0 \) for all \( V\in[V_0,1] \). Moreover, from Equation~\eqref{eq:S}, \( S(V_0)=S(1) \).

	Define the auxiliary quantity
	\[ B\coloneq x(1+|\Phi|^2 / 4) - q =(1-q)+\frac{x|\Phi|^2}{4}-(1-x).
	\]
	We claim that \( B /x'(V)=\mathcal{O}(V_0-V) \) for all \( V\in[0,V_0) \). To show this, fix \( V\in[0,V_0) \) and note that
	since \( x' \) is decreasing,
	\[
		1-x(V)=\int_V^{V_0}x'(t)dt\leq(V_0-V)x'(V).
	\]
	Meanwhile, by Cauchy--Schwarz,
	\begin{equation}
		|\Phi(V)|^2=\left|\int_V^{V_0}\Phi'(t)dt\right|^2\leq(V_0-V)\int_V^{V_0}|\Phi'(t)|^2dt.\label{eq:cs}
	\end{equation}
	Integrating Equation~\eqref{eq:x''} backwards and using \( x\ge a \), we obtain
	\[
		x'(V)=\int_V^{V_0}x(t)|\Phi'(t)|^2dt\geq a\int_{V}^{V_0}|\Phi'(t)|^2dt.
	\]
	This gives \(|\Phi(V)|^2\leq(V_0-V)x'(V)/a\).
	By Equation~\eqref{eq:q'},
	\[
		|1 -q(V)|=\left|\epsilon\int_V^{V_0}x^2\Im(\Phi\overline{\Phi'})dt\right|\leq\epsilon\int_V^{V_0}|\Phi||\Phi'|dt\leq \epsilon\sup_{t\in[V,V_0]}|\Phi(t)|\int_V^{V_0}|\Phi'|dt.
	\]
	Using Equation~\eqref{eq:cs} and Cauchy--Schwarz, we obtain
	\[
		|1-q(V)|\leq\epsilon(V_0-V)\int_V^{V_0}|\Phi'|^2dt\leq\frac{\epsilon}a(V_0 -V)x'(V).
	\]
	Together, these estimates imply that \( B /x'(V) = \mathcal{O}(V_0-V) \).

	Using Equation~\eqref{eq:q'}, we have
	\[
		B'=x'\left(1+\frac{|\Phi|^2}{4}\right)+x\left(\frac 12\Re(\overline{\Phi}\Phi')+\epsilon x\Im(\overline{\Phi}\Phi')\right).
	\]
	For almost every \( V\in[0,V_0) \),
	\begin{align*}
		\left(\frac{B^2}{xx'}\right)' & =\frac{2BB'}{xx'}-\frac{B^2}{x^2}-\frac{B^2x''}{xx'^2}                                                                                                                                          \\
		                              & =\frac{2B}{x}\left(1+\frac{|\Phi|^2}{4}\right)+\frac{2B}{x'}\left(\frac 12\Re(\overline{\Phi}\Phi')+\epsilon x\Im(\overline{\Phi}\Phi')\right)-\frac{B^2}{x^2}+\left|\frac{B\Phi'}{x'}\right|^2 \\
		                              & = \left(1+\frac{|\Phi|^2}{4}\right)^2+\frac{2B}{x'}\left(\frac 12\Re(\overline{\Phi}\Phi')+\epsilon x\Im(\overline{\Phi}\Phi')\right)-\frac{q^2}{x^2}+\left|\frac{B\Phi'}{x'}\right|^2
	\end{align*}
	where we used Equation~\eqref{eq:x''}. This gives
	\begin{equation}
		\left(\frac{B^2}{xx'}-S\right)'=\left|\frac{B\Phi'}{x'}+\left(\frac 12+i\epsilon x\right)\Phi\right|^2+\left(\frac 14-(\epsilon^2-\mu^2)x^2\right)|\Phi|^2+\frac{|\Phi|^4}{16}.
		\label{eq:B'}
	\end{equation}
	Since \( B/x'=\mathcal{O}(V_0-V) \) for all \( V\in[0,V_0) \), we have \( B\Phi'/x'\in L^2(0,V_0) \). Moreover, \( \Phi\in H_0^1((0,1);\mathbb{C})\hookrightarrow L^\infty(0,1) \). Hence, the right-hand side of Equation~\eqref{eq:B'} belongs to \( L^1(0,V_0) \).

	Observe that
	\[
		\left(\frac{B^2}{xx'}-S\right)_{V=0}=\frac{a^2}{ax'(0)}-S(0)=\frac{a(1-f_0)}{x'(0)}\ge 0,
	\]
	and
	\[
		\lim_{V\uparrow V_0}\left(\frac{B^2}{xx'}-S\right)=-S(V_0)=-S(1)<0,
	\]
	by the admissibility condition \( S(1)>0 \), where we used the estimate \( B^2 /(xx')=\mathcal{O}((V_0-V)^2x') \). Since \( B^2/(xx')-S \) is absolutely continuous on every interval \( [0,V] \) with \( V<V_0 \), we may integrate Equation~\eqref{eq:B'} over \( [0,V] \). Taking the limit \( V\uparrow V_0 \) and using the integrability of the right-hand side, we obtain
	\begin{align*}
		0 & >\int_0^{V_0}\left|\frac{B\Phi'}{x'}+\left(\frac 12+i\epsilon x\right)\Phi\right|^2dV+\int_0^1\left(\frac{|\Phi|^2}{4}+\frac{|\Phi|^4}{16}\right)dV \\
		  & \quad-(\epsilon^2-\mu^2)\int_0^{V_0}x^2|\Phi|^2dV.
	\end{align*}
	Since \( q(0)=0 \) and \( q(1)=1 \), Equation~\eqref{eq:q'} implies that \( \Phi\not\equiv0 \). Rearranging and discarding the non-negative terms, we obtain
	\[
		\epsilon^2-\mu^2>\frac{\int_0^1(|\Phi|^2/4+|\Phi|^4/16)\,dV}{\int_0^1x^2|\Phi|^2\,dV}.
	\]
	In particular, since \( x\leq1 \) and \( \Phi\not\equiv0 \),
	\[
		\frac{\int_0^1(|\Phi|^2/4+|\Phi|^4/16)\,dV}{\int_0^1x^2|\Phi|^2\,dV}
		>\frac{\int_0^1|\Phi|^2/4\,dV}{\int_0^1|\Phi|^2\,dV}=\frac14.
	\]
\end{proof}
\begin{remark}
	Notice that the proof of Theorem~\ref{thm:necessity} only uses the antitrapping condition at \( V=1 \), i.e.\ \( \partial_Ux(1)<0 \) required by the eRN horizon. This implies that Theorem~\ref{thm:necessity} extends to a more general class of gluing solutions admitting antitrapped surfaces.
\end{remark}
\section{Sufficiency}\label{sec:sufficiency}
In this section, we prove the sufficiency of the bound \(\epsilon^2-\mu^2>1/4\). We first construct a \(C^0\) gluing solution explicitly in Section~\ref{sec:c0_sol}, and then modify the construction in Section~\ref{sec:cn_sol} to obtain a \(C^n\) gluing solution for any finite \(n\).\subsection[Construction of a C0 Gluing Solution]{Construction of a \( C^0 \) Gluing Solution}\label{sec:c0_sol}
\begin{theorem}
	For any \(\epsilon>0\) and \(\mu\geq0\) satisfying \(\epsilon^2-\mu^2>1/4\), there exists a \(C^0\) gluing solution \((\Phi,\epsilon,\mu)\).\label{thm:su_c0}
\end{theorem}
We first reformulate the characteristic equations in radius coordinates in Section~\ref{sec:pd}. In Section~\ref{sec:constant_S}, we introduce a profile (not necessarily a valid solution by itself) for which \(S\) is constant near the terminal endpoint. This profile forms the basis of the construction in Section~\ref{sec:su_c0}, which completes the proof of Theorem~\ref{thm:su_c0}.
\subsubsection{Polar Decomposition}\label{sec:pd}
It is convenient to use \( x \) as the independent variable instead of \( V \) when constructing a \( C^0 \) gluing solution.
Let \[ \Phi(V)=\rho(x(V))e^{i\theta(x(V))} \] be the polar decomposition of the complex scalar field. We write \( \mathcal{Q} \) for the charge as a function of \( x \), so that \( \mathcal{Q}(x(V))=q(V) \). On the branch \(x'>0\), assuming \(\rho>0\) on \((a,1)\) and fixing \(x'(0)\), it is sufficient to prescribe \( \rho(x) \) and \( \mathcal{Q}(x) \) to determine the characteristic data up to an additive constant in the phase. To see this, observe that from Equation~\eqref{eq:q'},
\(
q'=\epsilon x^2\Im(\Phi\overline{\Phi'})=-\epsilon x^2\rho^2\theta_x x',
\)
i.e.
\begin{equation}
	\theta_x=-\frac{\mathcal{Q}_x}{\epsilon x^2\rho^2}.\label{eq:theta'}
\end{equation}
Then Equation~\eqref{eq:x''} can be written as
\(x''=-x(\rho_x^2+\rho^2\theta_x^2)(x')^2=-H(x(V))(x')^2\)
where
\begin{equation}
	H(x)\coloneq x\rho_x(x)^2+\frac{\mathcal{Q}_x(x)^2}{x^3\epsilon^2\rho(x)^2}.\label{eq:H_def}
\end{equation}
We assume \( \rho\in C^0([a,1])\cap H_\text{loc}^1(a,1) \) and \( \mathcal{Q}\in W^{1,\infty}(a,1) \) throughout Section~\ref{sec:c0_sol}. We also assume \(\int_a^u H(x)\,dx<\infty\) for every \(u\in(a,1)\). These assumptions are stronger than the regularity requirements for a \( C^0 \) gluing solution, but they are sufficient to construct a solution for Theorem~\ref{thm:su_c0}. In particular, these ensure \( \theta_x\in L^1_\text{loc}(a,1) \) and \( H\in L^1_\text{loc}(a,1) \).

Integrating \( x''/x'=-H(x)x' \) with respect to \( V \) twice, we find
\begin{equation}
	V=\int_a^{x(V)}\frac{dx}{x'}=\frac 1{x'(0)}\int_{a}^{x(V)}\exp\left(\int_{a}^{y}H(z)dz\right)dy.
	\label{eq:V}
\end{equation}
The right-hand side is non-negative and strictly increasing in \( x \). Hence, Equation~\eqref{eq:V} can be inverted to give \( x(V)>0 \) as a function of \( V \).

By Lemma~\ref{lem:affine_rescaling} and Remark~\ref{rmk:gluing_interval},
we may normalise \(x'(0)=1\) and construct a gluing solution on the interval \([0,D]\), where
\[
	D\coloneq\int_a^1\exp\left(\int_a^y H(z)\,dz\right)dy.
\]
To satisfy the terminal condition \(x'(D)=0\) at a finite affine parameter, we require
\(
\int_a^1 H(x)\,dx=\infty\) and \(D<\infty\).
It remains to construct profiles \(\rho\) and \(\mathcal Q\) satisfying these requirements, the prescribed boundary conditions and the admissibility condition \(S>0\). The resulting solution can then be rescaled to the interval \([0,1]\).
\begin{remark}
	For this construction, we impose
	\( \mathcal{Q}(a)=0 \), \( \mathcal{Q}(1)=1 \), \( \rho(a)=\rho(1)=0 \), \( \rho(x)>0 \) for \( x\in(a,1) \) and \( S(V)>0 \) for \( V\in[0,D] \).
\end{remark}
\subsubsection[Constant-S Profile]{Constant-\( S \) Profile}\label{sec:constant_S}
For a fixed \( k>0 \), set \( \rho(x)=\sqrt{k(1-x)} \) and
\[
	\mathcal{Q}(x)=\mathcal{Q}_*(x)\coloneq x\sqrt{1-\mu^2x^2\rho(x)^2}=x\sqrt{1-\mu^2x^2k(1-x)}.
\]
Choose \(c\in(a,1)\) such that \(\mu^2k(1-c)<1\). On \([c,1]\), these profiles satisfy the regularity assumptions of Section~\ref{sec:pd} and the terminal conditions \(\rho(1)=0\) and \(\mathcal{Q}_*(1)=1\). Moreover, by construction, \( S'=1-\mathcal{Q}^2 /x^2-\mu ^2x^2 \rho ^2\equiv 0 \) (i.e.\ \( S \) is constant).
Substituting the expression for \( \rho \) into Equation~\eqref{eq:H_def},
\begin{equation}
	(1-x)H(x)=\frac{kx}4+\frac{\mathcal{Q}_x^2}{\epsilon^2kx^3}.\label{eq:1-xH}
\end{equation}
Since \( \mathcal{Q}_x(1)=1+\mu ^2 k /2\), we have \( \lim_{x\uparrow 1}(1-x)H(x)=\gamma(k) \)
where
\[
	\gamma(k)\coloneq \frac k 4+\frac{(1+\mu^2k/2)^2}{\epsilon^2k}.
\]
Taylor's theorem gives
\[
	H(x)=\frac{\gamma(k)}{1-x}+R(x)
\]
where \( R(x)=\mathcal{O}(1) \) as \( x\uparrow 1 \).
Integrating \( x''/x'=-H(x)x' \) with respect to \( V \) in the range such that \( x(V)\in(c,1) \), we obtain
\begin{align*}
	x'|_{x=u} & =x'|_{x=c}\exp\left(-\int_{c}^{u}H(y)dy\right)=x'|_{x=c}\exp\left(-\int_{c}^{u}\left(\frac{\gamma(k)}{1-y}+R(y)\right)dy\right) \\
	          & =\frac{x'|_{x=c}}{(1-c)^\gamma}(1-u)^\gamma\exp\left(-\int_{c}^{u}R(y)dy\right).
\end{align*}
Since \( R(y) \) is bounded, \( C(c)\coloneq \frac{x'|_{x=c}}{(1-c)^\gamma}e^{-\int_c^1R(y)dy} \) is a finite positive constant. Thus, \( x'|_{x=u}\sim C(c)(1-u)^\gamma \) as \( u\uparrow 1 \). Hence, the condition \( \int_c^1H(x)dx=\infty \) from Section~\ref{sec:pd} is satisfied.
\begin{lemma}
	Let \( \epsilon>0 \) and \( \mu\geq 0 \). Then \( \gamma(k) \) attains its minimum over \( k>0 \) uniquely at \( k=2/\sqrt{\epsilon^2+\mu^4} \). Moreover, \( \min_{k>0}\gamma(k)<2 \) if and only if \( \epsilon^2-\mu^2>1/4 \). In this case, the minimiser satisfies \( k<4 \).\label{lem:gamma}
\end{lemma}
\begin{proof}
	By the arithmetic--geometric mean inequality,
	\[
		\gamma(k)=\frac{\epsilon^2+\mu^4}{4\epsilon^2}k+\frac{1}{\epsilon^2k}+\frac{\mu^2}{\epsilon^2}
		\geq\frac{\sqrt{\epsilon^2+\mu^4}+\mu^2}{\epsilon^2}
		=\frac{1}{\sqrt{\epsilon^2+\mu^4}-\mu^2}
	\]
	with equality if and only if \( k=2/\sqrt{\epsilon^2+\mu^4} \). Since \( \epsilon>0 \), we have \( \sqrt{\epsilon^2+\mu^4}>\mu^2 \). Hence, \( \min_{k>0}\gamma(k)<2 \) if and only if \( \sqrt{\epsilon^2+\mu^4}>\mu^2+1/2 \), which holds if and only if \( \epsilon^2-\mu^2>1/4 \). In this case, the minimiser satisfies \( k<2/(\mu^2+1/2)\leq 4 \).
\end{proof}
\subsubsection{Profile Construction}\label{sec:su_c0}
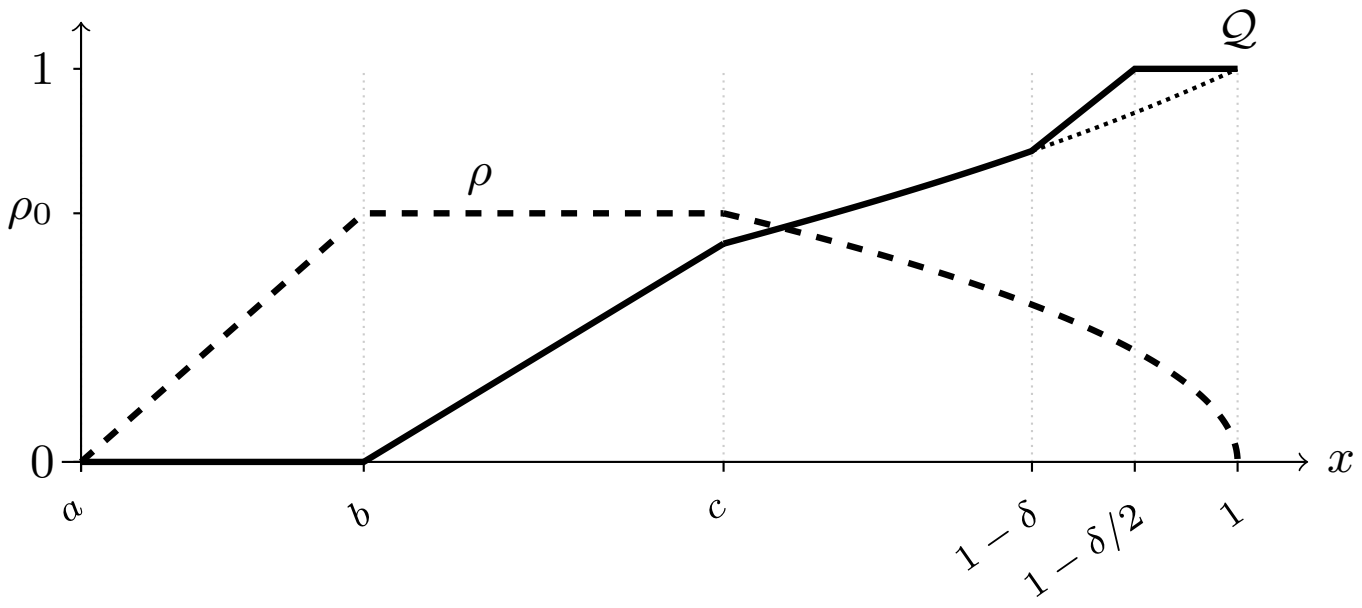
\begin{figure}[!htbp]
	\centering
	\begin{tikzpicture}[x=8.5cm,y=2.6cm,font=\small,
  declare function={qstar(\x)=\x*sqrt(1-\x^2*(1-\x));}]
  \foreach \x/\tick in {.1/a,.32/b,.6/c,.84/{1-\delta},.92/{1-\delta/2},1/1}{
    \draw[gray!40,densely dotted] (\x,0) -- (\x,1);
    \draw (\x,0) -- ++(0,-.025);
    \node[below,font=\scriptsize,rotate=35,anchor=north east] at (\x,-.025) {$\tick$};
  }
  \draw[->] (.085,0) -- (1.055,0) node[right] {$x$};
  \draw[->] (.1,-.025) -- (.1,1.12);
  \foreach \y/\tick in {0/0,.63246/\rho_0,1/1}
    \draw (.1,\y) -- ++(-.006,0) node[left] {$\tick$};
  \draw[thick,densely dotted] plot[domain=.84:1,samples=25] (\x,{qstar(\x)});
  \draw[very thick] (.1,0) -- (.32,0) -- (.6,{qstar(.6)})
    plot[domain=.6:.84,samples=35] (\x,{qstar(\x)})
    -- (.92,1) -- (1,1) node[above] {$\mathcal{Q}$};
  \draw[very thick,dashed] (.1,0) -- (.32,{sqrt(.4)}) -- (.6,{sqrt(.4)})
    plot[domain=.6324555:0,samples=65] ({1-\x^2},\x);
  \node[above] at (.41,{sqrt(.4)}) {$\rho$};
\end{tikzpicture}

	\caption{Charge \(\mathcal{Q}\) (solid) and scalar amplitude \(\rho\) (dashed) for
		\(k=\mu=1\). The dotted curve continues the unmodified charge \(\mathcal{Q}_*(x)\)
		from \(1-\delta\) to \(1\).}\label{fig:gluing-profiles}
\end{figure}

We now take \( k=2/\sqrt{\epsilon^2+\mu^4} \). By Lemma~\ref{lem:gamma} and the assumption of Theorem~\ref{thm:su_c0}, we have \( k<4 \) and \( \gamma(k)<2 \).
Fix \( b \) and \( c \) such that \(0<a<b<c<1 \) and \( \mu ^2k(1-c) < 1 /2 \). Let \(0<\delta<1-c\). We construct the profiles on three intervals \( [a,b] \), \( [b,c] \) and \( [c,1] \) as shown in Figure~\ref{fig:gluing-profiles}. The charge in the last interval is modified in the region \( [1-\delta,1] \) to ensure the finite affine gluing interval \( [0,D] \) discussed in Section~\ref{sec:pd}.
Define \( \rho_0 = \sqrt{k(1-c)} \). Then the unmodified amplitude and charge profiles are given by
\begin{align*}
	\rho(x)        & =\begin{cases}
		                  \rho _0(x-a)/(b-a) & a\le x\le b \\
		                  \rho _0            & b\le x\le c \\
		                  \sqrt{k(1-x)}      & c\le x\le 1
	                  \end{cases},          \\
	\mathcal{Q}(x) & =\begin{cases}
		                  0                           & a\le x\le b \\
		                  \mathcal{Q}_*(c)(x-b)/(c-b) & b\le x\le c \\
		                  x\sqrt{1-\mu^2x^2\rho(x)^2} & c\le x\le 1
	                  \end{cases}.
\end{align*}
That is, the amplitude increases linearly, then remains constant and finally decreases to zero in the form of the constant-\( S \) profile,
while the charge stays zero, then increases linearly and finally follows the constant-\( S \) profile in the last interval.

The profiles satisfy the regularity assumptions and boundary conditions for \(\rho\) and \(\mathcal Q\) in Section~\ref{sec:pd}. Moreover, since \(\rho\) is linear and \(\mathcal Q_x=0\) near \(x=a\), we have \(\int_a^u H(x)dx<\infty\) for every \(u\in(a,1)\). It remains to verify the admissibility condition and the behaviour at the terminal endpoint.
For the first interval, \( S'=1-\mathcal{Q}^2 /x^2-\mu ^2x^2 \rho ^2 \ge 1-\mu ^2 \rho_0^2 > 1 /2 \) for all \( x\in[a,b] \).
On the second interval \( [b,c] \), \( \mathcal{Q}(x)^2 /x^2+\mu ^2 x^2 \rho _0^2\le \mathcal{Q}_*(c)^2 /c^2 + \mu ^2c^2 \rho _0^2=1 \) by the definition of \( \mathcal{Q}_* \), so \( S'\ge 0 \) for all \( x\in[b,c] \).
Finally, \( S \) stays constant on the last interval \( [c,1) \) by construction. Together with \( S(0)=af_0\), these estimates imply that \( S>0 \) for all \( x\in[a,1) \).

However, the affine length
\[
	\int_a^u\frac{dx}{x'}\geq \int_c^u\frac{dx}{x'}\asymp \int_c^u\frac{dx}{C(1-x)^\gamma}
\]
diverges as \( u\uparrow 1 \) if \( \gamma\ge 1 \), not covering the full range \( 0 < \gamma < 2 \) for \( \epsilon^2-\mu^2>1/4 \) as discussed in Section~\ref{sec:pd}.\footnote{Indeed, \( \gamma(k)\geq 1 \) for all \( k \) whenever \( \epsilon^2\le \mu^2+1 \), for example.} To overcome this, we modify the charge profile in the last interval \( [c,1] \) as follows (Figure~\ref{fig:gluing-profiles}).
\[
	\mathcal{Q}(x)=\begin{cases}
		\mathcal{Q}_*(x)                                                                  & c \le x\le 1-\delta            \\
		\mathcal{Q}_*(1-\delta) + \frac{2(1-\mathcal{Q}_*(1-\delta))}{\delta}(x-1+\delta) & 1-\delta \le x\le 1 -\delta /2 \\
		1                                                                                 & 1-\delta /2 \le x\le 1
	\end{cases}.
\]
On \( x\in(1-\delta,1-\delta /2) \), by the mean value theorem,
\[
	\mathcal{Q}_x=2\frac{1-\mathcal{Q}_*(1-\delta)}{\delta}=2\frac{\mathcal{Q}_*(1)-\mathcal{Q}_*(1-\delta)}{\delta}=2(\mathcal{Q}_*)_x(\xi)
\]
for some \( \xi\in[1-\delta,1] \). Then from Equation~\eqref{eq:1-xH} we get the \( \delta \)-independent bound \( K \):
\[
	(1-x)H(x)\le \frac k 4+\frac{4\max_{y\in[c,1]}(\mathcal{Q}_*)_x(y)^2}{\epsilon^2kc^3}\eqcolon K.
\]
Therefore,
\begin{align*}
	x'|_{x=1-\delta/2} & =x'|_{x=1-\delta}\exp\left(-\int_{1-\delta}^{1-\delta /2}H(y)dy\right) \\
	                   & \ge x'|_{x=1-\delta}\exp(-K\log 2)=2^{-K}x'|_{x=1-\delta},
\end{align*}
i.e.\ \( 2^{-K}x'|_{x=1-\delta}\le x'|_{x=1-\delta/2}\le x'|_{x=1-\delta} \) together with the monotonicity of \( x' \). But from Section~\ref{sec:constant_S}, \( x'|_{x=1-\delta}\sim C(c)\delta^\gamma \) as \( \delta\to 0 \). Hence, \( x'|_{x=1-\delta/2}\asymp\delta^\gamma\).

Thus, on the interval \( [1-\delta /2,1] \), \( \mathcal{Q}(x)=1 \), so \( H(x)=kx/(4(1-x)) \) and
\begin{align}
	x'|_{x=u} & =x'|_{x=1-\delta/2}\exp\left(-\frac k4\int_{1-\delta /2}^{u}\frac{y}{1-y}dy\right) \notag \\
	          & =x'|_{x=1-\delta/2}e^{k(u-1+\delta/2)/4}\left(\frac{1-u}{\delta /2}\right)^{k/4}.
	\label{eq:xprime_endpoint}
\end{align}
By monotonicity of \(x'\) and Equation~\eqref{eq:xprime_endpoint},
\[
	\int_{1-\delta}^1\frac{dx}{x'}\leq\frac{\delta}{2x'|_{x=1-\delta/2}}+\frac{\delta}{2x'|_{x=1-\delta/2}(1-k/4)}.
\]
Since \(x'|_{x=1-\delta/2}\geq 2^{-K}x'|_{x=1-\delta}\),
\begin{equation}
	\int_{1-\delta}^1(dx /x')\le \frac{2^{K-1}\delta}{x'|_{x=1-\delta}}\left(1+\frac{1}{1-k /4}\right).
	\label{eq:finite_integral}
\end{equation}
Since \( k < 4 \) from Lemma~\ref{lem:gamma}, the modified profile satisfies the finite affine length condition \( D<\infty \) (Equation~\eqref{eq:finite_integral}) and the boundary condition \( x'\to 0 \) as \( x\uparrow 1 \) (Equation~\eqref{eq:xprime_endpoint}).

It remains to check if the admissibility condition \( S>0 \) is still satisfied. Throughout \( 1-\delta\le x\le 1 \), \( \mathcal{Q}^2 /x^2-1 \le 2 \delta / c^2 \) and \( \mu ^{2}x^2 \rho ^2\le \mu ^2k \delta   \), so
\[
	S' \ge -\left(\frac{2}{c^2}+\mu ^2k\right)\delta.
\]
By Equation~\eqref{eq:finite_integral}, the duration of the interval \( [1-\delta,1] \) in \( V \) is \( \mathcal{O}(\delta^{1-\gamma}) \).  Since \(S\geq af_0\) on \([a,1-\delta]\), we obtain
\(
S\geq af_0-C_1\delta^{2-\gamma}
\)
throughout the modified interval, for some constant \(C_1>0\) independent of \(\delta\). Since \(\gamma<2\), choosing \(\delta>0\) sufficiently small ensures that \(S>0\) throughout the gluing segment.

Finally, the reparametrisation \( (U,V)\mapsto (DU, V /D) \) gives a \( C^0 \) gluing solution on the interval \( [0,1] \).
\begin{remark}
	The constructed profile \( \Phi(V) \) belongs to \( H_0^1((0,1);\mathbb{C}) \). Indeed, integrating first over \([0,V_1]\) and letting \(V_1\uparrow1\),
	\[
		\int_0^1|\Phi'|^2dV=-\int_0^1\frac{x''}{x}dV\le \frac{x'(0)-x'(1)}a = \frac{D}{a} < \infty.
	\]
Because \( \Phi \) is locally absolutely continuous on \( (0,1) \) and continuously extends to the endpoints, \( \Phi\in H^1((0,1);\mathbb{C}) \); furthermore, \( \Phi\in H_0^1((0,1);\mathbb{C}) \) since \(\rho(a)=\rho(1)=0\). Equations~\eqref{eq:x''} and~\eqref{eq:q'} then give \(x\in W^{2,1}(0,1)\) and \(q\in H^1(0,1)\), respectively.
\end{remark}
This construction proves Theorem~\ref{thm:su_c0}.
\subsection{Higher Regularity Gluing}\label{sec:cn_sol} We now extend the construction of the previous subsection to gluing solutions of arbitrary finite regularity.
\begin{theorem}
	Let \( n\in\mathbb{Z}_{>0}\). For any \( \epsilon>0 \) and \( \mu\ge 0 \) satisfying \( \epsilon^2-\mu^2>1/4 \), there exists a \( C^n \) gluing solution \( (\Phi,\epsilon,\mu) \).\label{thm:su_cn}
\end{theorem}
The proof begins with approximating the \( C^0 \) gluing solution smoothly. We then append corrective pulses to match the \( U \)-derivatives at the terminal endpoint (Definition~\ref{def:cn_sol}).
\subsubsection{Smooth Approximation}
Given a \(C^0\) gluing solution constructed in Section~\ref{sec:c0_sol}, we seek smooth approximations of its scalar field profile in \(C_c^\infty((0,1);\mathbb{C})\), allowing the terminal values of \(x\) and \(x'\) to vary.
\begin{proposition}
	There exists a neighbourhood \( N\subseteq \mathbb{R}^2\) of \( (1,0) \) such that, for each \( (\xi,\eta)\in N \), there exists a profile \( \Phi_{\xi,\eta} \in C_c^\infty((0,1);\mathbb{C}) \) for which \( x(0) = a \), \( x(1) = \xi \), \( x'(1)=\eta \), \( q(0)=0 \) and \( q(1) = 1 \), where \( x \) and \( q \) are calculated from \( \Phi_{\xi,\eta} \) by Equations~\eqref{eq:x''} and~\eqref{eq:q'}. Furthermore, with \( S(0)=af_0 /x'(0) \), the admissibility conditions hold.\label{prop:smooth_approximation}
\end{proposition}
\begin{remark}
	Notice that \( \Phi_{\xi,\eta} \) is generally not a \( C^0 \) gluing solution; this is deliberate since we will add corrective pulses to the end of the profile later.
\end{remark}
\begin{proof}
	Consider a \( C^0 \) gluing solution \( \Phi \) constructed in Section~\ref{sec:c0_sol}. Recall that on the initial interval \( x\in[a,b] \), \( \rho \) is linear and \( \mathcal{Q} \) is constant, so the phase is constant by Equation~\eqref{eq:theta'}. Without loss of generality, set the phase to be zero; then \( \Phi(V)\in \mathbb{R} \) in this initial interval, and furthermore \( \Phi(V)>0 \) and
	\[
		\Phi'(V)=\frac{\rho_0}{b-a}x'(V)>0
	\]
	in the interior of the interval. Let \( \chi\in C_c^\infty(0,1) \) be a real, non-negative, non-zero bump function with support inside this initial interval where \( a<x(V)<b \). Define \( \tilde{\Phi}\coloneq(1+\lambda)\Psi+i\tau\chi \) for some \( \lambda,\tau\in\mathbb{R} \), and \( \Psi\in H_0^1((0,1);\mathbb{C}) \) close to \( \Phi \) in the \( H^1 \) norm.

	For some fixed \((\Psi,\xi, \eta, \lambda, \tau)\),
	with \( \tilde{\Phi} \) as the scalar field,
	we may solve Equation~\eqref{eq:x''} backwards from \( x(1)=\xi \) and \( x'(1)=\eta \), and solve Equation~\eqref{eq:q'} from \( q(0)=0 \). Consider the map
	\[
		F(\Psi, \xi, \eta, \lambda, \tau)\coloneq \begin{pmatrix}
			x(0)-a \\
			q(1)-1
		\end{pmatrix}.
	\]
	We want to solve \( F=0 \) for \( (\lambda,\tau) \) as a function of \( (\xi,\eta,\Psi) \) using the implicit function theorem.
	The map \(F\) is smooth in all its arguments. Indeed, the map \(\widetilde\Phi\mapsto|\widetilde\Phi'|^2\) is a continuous quadratic map from \(H_0^1\) to \(L^1\), and hence smooth over the reals. Writing Equation~\eqref{eq:x''} as a first-order linear system
	\[
		\frac{d}{dV}\begin{pmatrix}x\\x'\end{pmatrix}=\mathsf{E}\begin{pmatrix}x\\x'\end{pmatrix},\quad
		\mathsf{E}=\begin{pmatrix}0&1\\-|\tilde\Phi'|^2&0\end{pmatrix},
	\]
	we see that the solution \((x,x')\) depends smoothly in \(C^0\) on \(\mathsf{E}\in L^1\) and the terminal data \((\xi,\eta)\), by the iterated integral series whose \(j\)\textsuperscript{th} term is bounded by \(\|\mathsf{E}\|_{L^1}^j|(\xi,\eta)|/j!\). Finally, by the Sobolev embedding \(H^1(0,1)\hookrightarrow C^0([0,1])\), the integral
	\[
		q(V)=\epsilon\int_0^V x(t)^2\Im(\tilde\Phi(t)\overline{\widetilde\Phi'(t)})\,dt
	\]
	also depends smoothly on all the arguments in \(C^0([0,1])\), since integration from \(0\) to \(V\) defines a bounded linear map from \(L^1(0,1)\) to \(C^0([0,1])\). Note that \( F(\Phi,1,0,0,0)=0 \). We claim the Jacobian
	\[
		D_{(\lambda,\tau)}F=\begin{pmatrix}
			\partial_\lambda x(0) & \partial_\tau x(0) \\
			\partial_\lambda q(1) & \partial_\tau q(1)
		\end{pmatrix}
	\]
	is invertible at \( (\Phi,1,0,0,0) \). Indeed, by Lemma~\ref{lem:jacobian}, \( \partial_\lambda x(0)<0 \), \( \partial_\tau q(1) >0 \) and \( \partial_\tau x(0)=0 \) at \( (\Phi,1,0,0,0) \); hence the Jacobian determinant is non-zero. Therefore, by the implicit function theorem, there exist neighbourhoods \(\mathcal{N}\subset H_0^1((0,1);\mathbb{C})\) of \(\Phi\) and \(N\subset\mathbb{R}^2\) of \((1,0)\), and a smooth map \( (\xi,\eta,\Psi)\mapsto(\lambda(\xi,\eta,\Psi),\tau(\xi,\eta,\Psi)) \) such that
	\[ F(\Psi,\xi,\eta,\lambda(\xi,\eta,\Psi),\tau(\xi,\eta,\Psi))=0 .\]
	Equivalently, \( \tilde{\Phi}=(1+\lambda(\xi,\eta,\Psi))\Psi+i\tau(\xi,\eta,\Psi)\chi \) satisfies \( x(0)=a \), \( x(1)=\xi \), \( x'(1)=\eta \), \( q(0)=0 \) and \( q(1)=1 \).

	By the density of \( C_c^\infty((0,1);\mathbb{C}) \) in \( H_0^1((0,1);\mathbb{C}) \), pick \( \Psi\in C_c^\infty((0,1);\mathbb{C}) \) sufficiently close to \( \Phi \) in the \( H^1 \) norm and denote the resulting \( \tilde{\Phi} \) by \( \Phi_{\xi,\eta} \). It follows that \( \Phi_{\xi,\eta}\in C_c^\infty((0,1);\mathbb{C}) \).

	Observe from Equation~\eqref{eq:S} that \( S \) depends continuously on \( x \), \( q \), \( x' \) and \( \tilde{\Phi} \) in \( C^0 \) near the original solution \( \Phi \), since \( x'(0) \) and \( x \) are bounded away from zero. We have already shown that \( x \) and \( q \) depend continuously on the parameters in the \( C^1 \) and \( C^0 \) norms, respectively. Hence, a sufficiently close choice of \( \Psi \) and a sufficiently small neighbourhood \( N \) of \( (1,0) \) preserve the admissibility conditions \( S>0 \) and \( x>0 \).
\end{proof}
\begin{corollary}
	The profiles \(\Phi_{\xi,\eta}\) are supported in a common compact subset of \((0,1)\). In particular,
	\(
	\partial_V^j\Phi_{\xi,\eta}(0)=\partial_V^j\Phi_{\xi,\eta}(1)=0
	\)
	for all \(j\geq0\). Moreover, the map \((\xi,\eta)\mapsto\Phi_{\xi,\eta}\) is smooth into \(C^j([0,1];\mathbb{C})\) for every \(j\geq0\).\label{cor:smooth_approximation}
\end{corollary}
\begin{proof}
	Since \(\Psi\) and \(\chi\) are fixed smooth functions with compact support in \((0,1)\), we have
	\(
	\supp\Phi_{\xi,\eta}\subseteq\supp\Psi\cup\supp\chi\Subset(0,1)
	\).
	The smooth dependence of \(\Phi_{\xi,\eta}=(1+\lambda)\Psi+i\tau\chi\) on \((\xi,\eta)\) in every \(C^j\) norm follows immediately from the smooth dependence of \(\lambda\) and \(\tau\) on \((\xi,\eta)\).
\end{proof}
\subsubsection{Corrective Pulses}
The smooth profiles \( \Phi_{\xi,\eta} \) satisfy \( \partial_V^j\Phi_{\xi,\eta}(0)=\partial_V^j\Phi_{\xi,\eta}(1)=0 \) and \( \partial_U^j\Phi_{\xi,\eta}(0)=0 \), but not necessarily \( \partial_U^j \Phi_{\xi,\eta}(1)=0 \). To correct this, we add ``pulses'' to the end of the profile \( \Phi_{\xi,\eta} \).
The idea is to distribute the pulses over a long affine interval so that their effect on the characteristic geometry becomes arbitrarily small while retaining control over the transverse scalar derivatives.
Consider \(n\) non-negative bump functions \(f_1,\ldots,f_n\in C_c^\infty((0,1);\mathbb{R})\) with supports contained in pairwise disjoint intervals and normalised such that \(\int_0^1 f_j(t)dt=1\). We extend the gluing interval to \( [0,1+L] \) for some \( L>0 \) and define the new profile
\[
	\hat{\Phi}(V)=\begin{cases}
		\Phi_{\xi,\eta}(V)                       & 0\le V\le 1   \\
		\frac 1L\sum_{j=1}^n\alpha_jf_j((V-1)/L) & 1\le V\le 1+L
	\end{cases}
\]
with coefficients \( \alpha_j\in\mathbb{C} \) to be determined.
The parameters \((\xi,\eta)\) will be determined by matching \(x\) and \(x'\) at \(V=1\). By Corollary~\ref{cor:smooth_approximation} and the compact support of the \(f_j\), \(\hat{\Phi}\) is smooth across \(V=1\).
\begin{remark}\item[]
	\begin{enumerate}
		\item Since the pulses have disjoint supports, on the \( j \)\textsuperscript{th} pulse, \( \hat{\Phi}\overline{\hat{\Phi}'}=|\alpha_j|^2f_j(f_j)_t/L^3\in \mathbb{R} \). Hence \( q' =0 \) in the region \(  [1,1+L] \) by Equation~\eqref{eq:q'} and \( q(1+L)=q(1)=1 \).
		\item For fixed \(\alpha\), the integral \( \int_1^{1+L}\hat{\Phi} dV=\sum_{j=1}^n\alpha_j \) is independent of \( L \).
	\end{enumerate}
\end{remark}
Before choosing the coefficients, we first see that \( \hat{\Phi} \) can be made to be a \( C^0 \) gluing solution by taking \( L \) sufficiently large.

We restrict our attention to the region \( [1,1+L] \).
Consider the change of variables \( t=(V-1) /L\in[0,1] \) and define \( g_\alpha(t)\coloneq \sum_{j=1}^n\alpha_jf_j(t) \) where \( \alpha=(\alpha_1,\ldots,\alpha_n)^\intercal \). In the \( t \)-coordinate, if we set \( x^L(t)\coloneq x(1+Lt) \), Equation~\eqref{eq:x''} becomes
\begin{equation}
	x^L_{tt}=-\frac{1}{L^2}x^L |(g_\alpha)_t|^2.\label{eq:xL_tt}
\end{equation}
Integrating Equation~\eqref{eq:xL_tt} with the boundary conditions \( x^L(1)=1 \) and \( x^L_t(1)=0 \), we obtain the integral equations
\begin{equation}
	x^L_t(t) =\frac 1{L^2}\int_t^1x^L(s)|(g_\alpha)_t(s)|^2ds,\label{eq:xL_t_int}
\end{equation}
\begin{equation}
	x^L(t) =1-\frac 1{L^2}\int_t^1(s-t)x^L(s)|(g_\alpha)_t(s)|^2ds.\label{eq:xL_int}
\end{equation}
\begin{lemma}
	If \( \alpha \) is bounded, then \( \|x^L-1\|_{C^1([0,1])}=\mathcal{O}(L^{-2}) \) as \( L\to\infty \) uniformly in \( \alpha \).\label{lem:xL_bound}
\end{lemma}
\begin{proof}
	If \( \alpha \) is bounded, then \( \|(g_\alpha)_t\|_{L^2}\le C \) for some constant \( C>0 \) independent of \( L \). Then from Equation~\eqref{eq:xL_int}, \( \|x^L-1\|_{C^0([0,1])}\le C^2\|x^L\|_{C^0([0,1])}/L^2 \). So \( \|x^L\|_{C^0([0,1])}\le 2 \) for sufficiently large \( L \). Thus, \( x^L=1+\mathcal{O}(L^{-2}) \) as \( L\to\infty \) uniformly in \( \alpha \). Similarly, from Equation~\eqref{eq:xL_t_int}, \( x^L_t=\mathcal{O}(L^{-2}) \) as \( L\to\infty \) uniformly in \( \alpha \). The result follows by combining the two estimates.
\end{proof}
\begin{lemma}
	The map \((L^{-1},\alpha)\mapsto x^L\) extends smoothly to \(\mathbb{R}\times\mathbb{C}^n\) with values in \(C^1([0,1])\).\label{lem:xL_smooth}
\end{lemma}
\begin{proof}
	The coefficient \(L^{-2}|(g_\alpha)_t|^2\) in Equation~\eqref{eq:xL_tt} is polynomial in \(L^{-1}\) and the real and imaginary parts of \(\alpha_j\), and hence depends smoothly on \((L^{-1},\alpha)\) in \(L^1(0,1)\). By the smooth dependence of solutions of linear ODEs on their coefficients established in the proof of Proposition~\ref{prop:smooth_approximation}, the solution \(x^L\) depends smoothly on \((L^{-1},\alpha)\) in \(C^1([0,1])\). Since Equation~\eqref{eq:xL_tt} is well-defined also for non-positive values of \(L^{-1}\), this smooth dependence extends through \(L^{-1}=0\), at which \(x^L\equiv1\).
\end{proof}

Set \( \xi=x^L(0) \) and \( \eta=x^L_t(0)/L \). Then by Lemma~\ref{lem:xL_bound}, \( \xi=1+\mathcal{O}(L^{-2}) \) and \( \eta=\mathcal{O}(L^{-3}) \) as \( L\to\infty \) uniformly in \( \alpha \). These justify the assumption in Proposition~\ref{prop:smooth_approximation} that \( (\xi,\eta) \) is sufficiently close to \( (1,0) \) for sufficiently large \( L \). Thus, for sufficiently large \(L\), we have \((\xi,\eta)\in N\), uniformly for \(\alpha\) in bounded sets. With this choice of \((\xi,\eta)\), the radius and its derivative match at \(V=1\), and all the boundary conditions for \(C^0\) gluing are satisfied. By Proposition~\ref{prop:smooth_approximation}, the admissibility conditions hold on \([0,1]\). Moreover, Lemma~\ref{lem:xL_bound} ensures that \(x>0\) on \([1,1+L]\). It therefore remains to verify that \(S>0\) on the appended interval.\begin{lemma}
	For bounded \(\alpha\), we have the uniform bound \( \sup_{V\in[1,1+L]}|S(V)-S(1)|=\mathcal{O}(L^{-1}) \).\label{lem:S_bound}
\end{lemma}
\begin{proof}
	On the interval \( [1,1+L] \), we have \( q=1 \), \( x=1+\mathcal{O}(L^{-2}) \) and \( \hat{\Phi}=\mathcal{O}(L^{-1}) \). Hence,
	\begin{align*}
		S' & =1-\frac{q^2}{x^2}-\mu^2x^2|\hat{\Phi}|^2=1-\frac{1}{x^2}-\mu^2x^2|\hat{\Phi}|^2=\mathcal{O}(L^{-2}),
	\end{align*}
	and \( |S(V)-S(1)|\le\int_1^{1+L} |S'|\,dV=\mathcal{O}(L^{-1}) \) for all \( V\in[1,1+L] \). So the result follows.
\end{proof}
Let \( S_{\xi,\eta} \) denote \( S \) corresponding to \( \Phi_{\xi,\eta} \). Recall from the proof of Proposition~\ref{prop:smooth_approximation} that \( S_{\xi,\eta} \) depends continuously on \( (\xi,\eta) \) in \( C^0([0,1]) \). Since \( (\xi,\eta)\to (1,0) \) as \( L\to\infty \) uniformly in \( \alpha \), we have, for sufficiently large \( L \), \( S_{\xi,\eta }(1) \geq S_{1,0}(1)/2>0 \). Hence, for sufficiently large \( L \), Lemma~\ref{lem:S_bound} guarantees that \( S(V)>0 \) for all \( V\in[1,1+L] \) uniformly in \( \alpha \).
\subsubsection{Change of Coordinates}
Let \( t= (V-1) / L \in[0,1]\) as before, set \( y=LU \), and rescale the scalar field as \(  X^L(y,t)=L\hat{\Phi}(y / L, 1+tL) \). Since \(dU\,dV=dy\,dt\), the metric retains its double-null form with the same conformal factor. The normalization \(\Omega^2=1\) on \(U=0\) thus carries over to \(y=0\).
Write \(\ell=\log\Omega^2\), \(A=A_y\,dy\), and \(D_y=\partial_y+i\epsilon A_y\). In these coordinates, Equations~\eqref{eq:Q_V} and~\eqref{eq:A_UV}--\eqref{eq:Phi_UV} take the following form:
\begin{align}
	\hat{q}_t         & = \epsilon L^{-2}\hat{x}^2\Im(X^L\overline{X^L_t}), \label{eq:q_t}                                                                                                    \\
	\partial_t A_y    & = -\frac{e^\ell \hat{q}}{2\hat{x}^2}, \label{eq:A_t}                                                                                                                  \\
	\hat{x}_{yt}      & = -\frac{\hat{x}_y \hat{x}_t}{\hat{x}}+\frac{e^\ell}{4\hat{x}} \left(\frac{\hat{q}^2}{\hat{x}^2}-1+L^{-2}\mu^2\hat{x}^2|X^L|^2\right), \label{eq:x_yt}                \\
	\ell_{yt}         & = e^\ell\left(\frac{1}{2\hat{x}^2}-\frac{\hat{q}^2}{\hat{x}^4}\right) +\frac{2\hat{x}_y \hat{x}_t}{\hat{x}^2}-2L^{-2}\Re(D_yX^L\,\overline{X^L_t}), \label{eq:ell_yt} \\
	(\hat{x}D_yX^L)_t & = -\hat{x}_y X^L_t-\frac{e^\ell}{4} \left(\frac{i\epsilon\hat{q}}{\hat{x}}+\mu^2\hat{x}\right)X^L. \label{eq:KG}
\end{align}
Along the gluing hypersurface \( y=0 \), \( \hat{x}(0,t)=x^L(t) \), \( \hat{q}(0,t)=1 \) and \( X^L(0,t)=g_\alpha(t) \).
Note that the contributions from the scalar field are suppressed by a factor of \(L^{-2}\) in Equations~\eqref{eq:q_t}, \eqref{eq:x_yt} and~\eqref{eq:ell_yt}, while the contributions from \( \epsilon \) and \( \mu \) remain in Equation~\eqref{eq:KG}.

We fix the residual gauge freedoms by imposing \(\Omega^2=1\) and \(A_U=0\) along \(V=0\).
The incoming Schwarzschild data are then
\[
	\ell(U,0)=A_U(U,0)=\Phi(U,0)=q(U,0)=0,\qquad
	x(U,0)=a-\frac{f_0}{4x_V(0,0)}U.
\]
Thus \(x_U(U,0)=-f_0/(4x_V(0,0))\) and all higher \(U\)-derivatives of \(x\) vanish along \(V=0\). These data depend smoothly on \((\xi,\eta)\), since \(x_V(0,0)>0\) depends smoothly on \((\xi,\eta)\).
\begin{proposition}
	For every \(j\geq0\), the transverse derivatives
	\[
		\partial_y^j\hat{x},\quad \partial_y^j\ell,\quad \partial_y^j X^L,\quad
		\partial_y^j\hat{q},\quad \partial_y^j A_y
	\]
	evaluated along \(y=0\) extend smoothly as \(C^1([0,1])\)-valued functions of \((L^{-1},\alpha)\) to a neighbourhood of each \((0,\alpha_*)\), where \(\alpha_*\in\mathbb C^n\).\label{prop:smooth_transport}
\end{proposition}
\begin{proof}
	Suppose that the transverse derivatives of \(\hat{x}\), \(\ell\) and \(X^L\) up to order \(j\) are known along \(y=0\) as \(C^1\) functions of \(t\). At each step below, we differentiate up to \(j\) times with respect to \(y\), restrict to \(y=0\) and integrate in \(t\) from \(0\) to \(t\).

	First, Equation~\eqref{eq:q_t} determines the transverse derivatives of \(\hat{q}\) through order \(j\), and Equation~\eqref{eq:A_t} then gives those of \(A_y\). Next, by the product rule, Equation~\eqref{eq:x_yt} gives
	\[
		(\hat{x}\hat{x}_y)_t=\frac{e^\ell}{4}
		\left(\frac{\hat{q}^2}{\hat{x}^2}-1+L^{-2}\mu^2\hat{x}^2|X^L|^2\right).
	\]
	This determines \(\hat{x}\hat{x}_y\) and hence \(\hat{x}_y\) through order \(j\). We can now integrate Equation~\eqref{eq:KG} for \(\hat{x}D_yX^L\) and recover \(D_yX^L\) through the same order. Finally, Equation~\eqref{eq:ell_yt} determines the transverse derivatives of \(\ell_y\) through order \(j\), since both \(\hat{x}_y\) and \(D_yX^L\) are now known. Since \(\hat{x}\) is bounded away from zero along \(y=0\), division by \(\hat{x}\) and the identity \(X^L_y=D_yX^L-i\epsilon A_yX^L\) give the transverse derivatives of \(\hat{x}\), \(\ell\) and \(X^L\) up to order \(j+1\). Moreover, each step preserves smooth parameter dependence, since multiplication, division by functions bounded away from zero, differentiation from \(C^1\) to \(C^0\), and integration from \(C^0\) to \(C^1\) are smooth operations.

	It remains to establish smooth dependence of the initial values of the transverse derivatives at \(t=0\). The same recursive argument applied to the unscaled equations on the interval \(V\in[0,1]\), with the incoming Schwarzschild data at \(V=0\), gives smooth dependence of the transverse derivatives at \(V=1\) on \((\xi,\eta)\), since the core profile \(\Phi_{\xi,\eta}\) depends smoothly on \((\xi,\eta)\) in every \(C^j\) norm. By Lemma~\ref{lem:xL_smooth}, \((\xi,\eta)=(x^L(0),L^{-1}x^L_t(0))\) depends smoothly on \((L^{-1},\alpha)\).

	Under the coordinate transformation, the transverse derivatives of \(\hat{x}\), \(\ell\) and \(\hat{q}\) of order \(j\) acquire a factor \(L^{-j}\), whereas those of \(A_y=L^{-1}A_U\) acquire a factor \(L^{-(j+1)}\). For the scalar field,
	\[
		\partial_y^j X^L(0,0)=L^{1-j}\partial_U^j\hat{\Phi}(0,1),\qquad j\geq1,
	\]
	while \(X^L(0,0)=0\). Hence all initial values of the transverse derivatives extend smoothly through \(L^{-1}=0\).

	Finally, along \(y=0\), we have \(\hat{x}=x^L\), \(\ell=0\) and \(X^L=g_\alpha\), all of which depend smoothly on \((L^{-1},\alpha)\) in \(C^1([0,1])\). By induction, the desired smooth dependence holds at every finite transverse order.
\end{proof}

We introduce an affine parameter \(s\) along the transverse null geodesics \(t=\mathrm{const}\) of the limiting geometry, normalised by \(s(0,t)=0\) and \(s_y(0,t)=1\). As shown in Section~\ref{sec:limiting_solution}, the limiting geometry satisfies \(\ell=-2\log(1+yt/4)\). Integrating \(s_y=e^\ell\) near \(y=0\) gives \(s=y/(1+yt/4)\). Equation~\eqref{eq:KG} takes a particularly useful form in the \( (s,t) \)-coordinates in the limit \(L^{-1}\to0\) after a gauge transformation given by
\[
	A\mapsto A+d\zeta,\qquad X^L\mapsto e^{-i\epsilon\zeta}X^L
\]
where \( \zeta =2\log(1+yt /4) \).
In the new coordinates and gauge, let \(J_j^L(t)\coloneq\partial_s^j X^L(0,t)\).
\begin{lemma}\label{lem:matching_equivalence}
	For finite \(L>0\), the conditions \(J_j^L(1)=0\) for all \(0\leq j\leq n\) are equivalent to the terminal transverse matching conditions \(\partial_U^j\hat{\Phi}(0,1+L)=0\) for all \(0\leq j\leq n\).
	Moreover, for each \(j\geq0\), the map \((L^{-1},\alpha)\mapsto J_j^L\) extends smoothly through \(L^{-1}=0\) with values in \(C^1([0,1])\).
\end{lemma}
\begin{proof}
	Since \(y_s(0,t)=1\) and \(\zeta(0,t)=0\), the chain rule and the Leibniz rule give
	\[
		J_j^L(t)=\partial_y^j X^L(0,t)+\sum_{k=0}^{j-1}a_{jk}(t)\partial_y^k X^L(0,t),
	\]
	where the derivatives on the right are taken in the original gauge and the coefficients \(a_{jk}\) are smooth functions of \(t\) independent of \(L\) and \(\alpha\).
	This relation is triangular with unit diagonal. Since \(\partial_y^j X^L(0,1)=L^{1-j}\partial_U^j\hat{\Phi}(0,1+L)\), the matching conditions are equivalent for finite \(L>0\).
	Smooth dependence through \(L^{-1}=0\) follows from the same relation and Proposition~\ref{prop:smooth_transport}.
\end{proof}
It therefore suffices to enforce the terminal matching conditions in the new coordinates and gauge.

\subsubsection{The Limiting Solution}\label{sec:limiting_solution}
Before considering the finite gluing length, we first solve for the coefficients in the limiting case \(L^{-1}=0\).
At \(L^{-1}=0\), the limiting solution of Equations~\eqref{eq:q_t},~\eqref{eq:A_t},~\eqref{eq:x_yt} and~\eqref{eq:ell_yt} is
\[
	\hat{x}=\hat{q}=1,\qquad \ell(y,t)=-2\log\left(1+\frac{yt}4\right),\qquad A_y(y,t)=-\frac{t}{2(1+yt/4)}.
\]
The metric and the electromagnetic potential then take the form
\[
g=-dsdt-\frac{s^2}4dt^2+d\Omega^2_2,\qquad A=\frac s 2dt,
\] 
respectively. The metric is locally that of \( \mathrm{AdS}_2\times S^2 \), with both factors of unit curvature radius, reproducing the near-horizon geometry of eRN discussed in Section~\ref{sec:introduction}.

These expressions satisfy the limiting equations and reproduce the limiting transverse derivatives along \(y=0\) by uniqueness of the transport equations and agreement of the initial data at \(t=0\).

We write \(X\) for the limiting scalar field in the new coordinates and gauge.
After the change of coordinates and gauge transformation, Equation~\eqref{eq:KG} becomes
\begin{equation}
	4X_{ts}=s^2X_{ss}+2sX_s-i\epsilon(2sX_s+X)-\mu ^2X.
	\label{eq:limiting_KG}
\end{equation}
Let \( J_j(t)\coloneq\partial^j_s X(0,t) \). Then we know that \( J_0(t)=X(0,t)=g_\alpha(t),\ J_1(0)=\partial_U\Phi_{1,0}(1),\ J_j(0)=0\ (2\le j\le n) \) and we want to achieve \( J_j(1)=0 \) for all \( j=0,\ldots,n \).
\begin{lemma}
	The values \( J_j(t) \) satisfy the recurrence relation \( (J_{j+1})_t=c_jJ_j \) where
	\[
		c_j=\frac{j(j+1)-i\epsilon(2j+1)-\mu^2}{4}\ne0 \qquad (0\le j<n).
	\]
	\label{lem:recurrence}
\end{lemma}
\begin{proof}
	Differentiating Equation~\eqref{eq:limiting_KG} \(j\) times with respect to \(s\) and evaluating at \(s=0\), we obtain by the Leibniz rule
	\[
		4(J_{j+1})_t=j(j-1)J_j+2jJ_j-i\epsilon(2j+1)J_j-\mu^2J_j.
	\]
	Combining the first two terms and dividing by \(4\) gives the desired recurrence relation. Since \(\epsilon>0\), we have \(\Im(c_j)=-\epsilon(2j+1)/4<0\), so \(c_j\ne0\).
\end{proof}
By Lemma~\ref{lem:recurrence} and induction, for \(1\leq j\leq n\) we have
\begin{equation}
	J_j(t)=\frac{\prod_{k=1}^{j-1}c_k}{(j-1)!}\left(\partial_U\Phi_{1,0}(1)t^{j-1}+c_0\int_0^t (t-\tau)^{j-1}g_\alpha(\tau)d\tau\right).\label{eq:Jj}
\end{equation}
Thus, the condition \( J_k(1)=0 \) for all \( k=0,\ldots,n \) is equivalent to the system of linear equations
\[
	\int_0^1 (1-\tau)^{j-1}g_\alpha(\tau)d\tau=
	\sum_{k=1}^n \alpha_k\left(\int_0^1 (1-\tau)^{j-1}f_k(\tau)d\tau\right)
	=-\frac{\partial_U\Phi_{1,0}(1)}{c_0}
\]
for all \( j=1,\ldots,n \).
Let \(\mathsf{M}\) be the matrix with entries \(\mathsf{M}_{jk}=\int_0^1(1-s)^{j-1}f_k(s)\,ds\).
By Lemma~\ref{lem:invertibility}, \(\mathsf{M}\) is invertible, so the system has the unique solution\footnote{Here, \( \boldsymbol{1} = (1,\ldots,1)^\intercal \).}
\[
	\alpha=-\frac{\partial_U\Phi_{1,0}(1)}{c_0}\mathsf{M}^{-1}\boldsymbol{1}.
\]
Denote this \( \alpha \) by \( \alpha_0 \).
\subsubsection{Exact Transverse Matching}
We identify \(\mathbb C^n\) with \(\mathbb R^{2n}\) and define \(T\) near \((0,\alpha_0)\) by
\[
	T(L^{-1},\alpha)_j=\frac{(j-1)!J_j^L(1)}{\prod_{k=0}^{j-1}c_k},\qquad 1\leq j\leq n,
\]
componentwise. This is well-defined since \( c_k\ne0 \) for all \( k=0,\ldots,n-1 \) (Lemma~\ref{lem:recurrence}). At \( L^{-1}=0 \), using Equation~\eqref{eq:Jj}, we have
\[
	T(0,\alpha)=\mathsf{M}\alpha+\frac{\partial_U\Phi_{1,0}(1)}{c_0}\boldsymbol{1}.
\]
In particular, \( T(0,\alpha_0)=0 \). Consequently, \( D_\alpha T(0,\alpha_0)=\mathsf{M} \). Furthermore, from Lemma~\ref{lem:invertibility}, \( \mathsf{M} \) is invertible, so \( D_\alpha T(0,\alpha_0) \) is invertible as a linear map. By Lemma~\ref{lem:matching_equivalence} and continuity of evaluation at \(t=1\) on \(C^1([0,1])\), the endpoint values \(J_j^L(1)\), and hence \(T\), depend smoothly on \((L^{-1},\alpha)\) near \((0,\alpha_0)\). Therefore, by the implicit function theorem, there exists a smooth map \( L^{-1}\mapsto\alpha(L^{-1}) \) defined in the neighbourhood of \( 0 \) such that \( T(L^{-1},\alpha(L^{-1}))=0 \) and \( \alpha(0)=\alpha_0 \). In particular, for sufficiently large \( L \), \( J_j^L(1)=0 \) for all \( j=0,\ldots,n \).
Thus, \( \partial_U^j\hat{\Phi}(0,1+L)=0 \) for all \( j=0,\ldots,n \) by Lemma~\ref{lem:matching_equivalence}.

Since \(\alpha(L^{-1})=\alpha_0+\mathcal{O}(L^{-1})\) as \(L\to\infty\), the coefficients remain bounded. Hence, by Lemmas~\ref{lem:xL_bound} and~\ref{lem:S_bound} and the preceding admissibility argument, \(x>0\) and \(S>0\) throughout \([0,1+L]\) for sufficiently large \(L\).

Finally, the normalisation
\[
	(U,V)\mapsto\left((1+L)U, \frac{V}{1+L}\right)
\]
restores the gluing hypersurface to \( [0,1] \) and preserves the gauge, admissibility conditions and matching by Lemma~\ref{lem:affine_rescaling}.
By Corollary~\ref{cor:smooth_approximation} and the compact support of the pulses, the normalised profile belongs to \(C_c^\infty((0,1);\mathbb C)\), so all its \(V\)-derivatives vanish at both endpoints.
This completes the proof of Theorem~\ref{thm:su_cn}.

\appendix
\section{Auxiliary Lemmas}
\begin{lemma}
	We have \( \partial_\lambda x(0) <0 \), \( \partial_\tau q(1) > 0 \) and \( \partial_\tau x(0)=0 \) at \( (\Phi,1,0,0,0) \), in the context of the proof of Proposition~\ref{prop:smooth_approximation}.\label{lem:jacobian}
\end{lemma}
\begin{proof}
	By the smooth dependence of \(x\) in \(C^1\) established in the proof of Proposition~\ref{prop:smooth_approximation}, Equation~\eqref{eq:x''} gives smooth dependence of \(x''\) in \(L^1\), and hence of \(x\) in \(W^{2,1}\). This justifies differentiating Equation~\eqref{eq:x''} with respect to the parameters \(\lambda\) and \(\tau\).
	Let \( u=\partial_\lambda x|_{\lambda=\tau=0} \). Clearly \( u(1)=u'(1)=0 \). With \( \tau=0 \), \( \tilde{\Phi}=(1+\lambda)\Phi \) and Equation~\eqref{eq:x''} becomes \( x''=-x(1+\lambda)^2|\Phi'|^2 \). Differentiating with respect to \( \lambda \) and evaluating at \( \lambda=0 \) gives
	\(
	u''=-2x|\Phi'|^2-u|\Phi'|^2
	\).
	Combining this with Equation~\eqref{eq:x''}, we obtain
	\begin{equation}
		(xu'- ux')'=-2x^2|\Phi'|^2.\label{eq:dotprime}
	\end{equation}
	Note that \( xu'-ux'=x^2(u /x)'\). Hence, integrating Equation~\eqref{eq:dotprime} backwards from \( V=1 \) and using the boundary conditions,
	\[
		x(V)^2\left(\frac{u}{x}\right)'(V)=2\int_V^1 x^2|\Phi'|^2dt.
	\]
	Integrating backwards again,
	\[
		\frac{u(V)}{x(V)}=-2\int_V^1\frac{1}{x(s)^2}\int_s^1 x(t)^2|\Phi'(t)|^2dt ds.
	\]
	But the right-hand side is strictly negative at \( V=0 \) since \( x>0 \) and \( \Phi\not\equiv0 \). Hence, \( u(0)=\partial_\lambda x(0)|_{\lambda=\tau=0}<0 \).

	Meanwhile, with \( \lambda=0 \), \( \tilde{\Phi}=\Phi+i\tau\chi \). This gives \( \partial_\tau|\tilde{\Phi}'|^2\big|_{\tau=0}=2\Re(\overline{\Phi}'i\chi') =0\) almost everywhere because \( \Phi' \) and \( \chi' \) are real on the support of \( \chi \) by construction. Let \( w=\partial_\tau x|_{\lambda=\tau=0}\). By the above argument, differentiating Equation~\eqref{eq:x''} with respect to \( \tau \) gives \( w''+|\Phi'|^2w=0 \) with boundary conditions \( w(1)=w'(1)=0 \). Then since \( |\Phi'|^2 \) is integrable, we have the unique solution \( w\equiv 0 \), i.e.\ \( \partial_\tau x(0)|_{\lambda=\tau=0}=0 \). Moreover, calculation gives \( \partial_\tau\Im(\tilde{\Phi}\overline{\tilde{\Phi}}')|_{\lambda=\tau=0}=\chi\Phi'-\Phi\chi'\). Thus, from Equation~\eqref{eq:q'} and integration by parts,
	\begin{align*}
		\partial_\tau q(1)|_{\lambda=\tau=0} & =\epsilon \int_0^1x^2(\chi\Phi'-\Phi\chi')dV                                                 \\
		                                     & =\epsilon \int_0^1(x^2\Phi'+(x^2\Phi)')\chi dV=2\epsilon\int_0^1(x^2\Phi'+x x'\Phi)\chi dV>0
	\end{align*}
	where we used the positivity of \( \chi \), \( \Phi \), \( \Phi' \), \( x \) and \( x' \) on the support of \( \chi \).
\end{proof}

\begin{lemma}
	The matrix \( \mathsf{M} \) is invertible.\label{lem:invertibility}
\end{lemma}
\begin{proof}
	Suppose that the rows of \(\mathsf{M}\) are linearly dependent. Then there exists \(v\in\mathbb{R}^n\setminus\{0\}\) such that
	\[
		\sum_{j=1}^n v_j \mathsf{M}_{jk}=\int_0^1 P(t)f_k(t)\,dt=0
	\]
	for all \(k=1,\ldots,n\), where \(P(t)=\sum_{j=1}^n v_j(1-t)^{j-1}\) is a non-zero polynomial of degree at most \(n-1\). Since the \(f_k\) are non-negative with unit integral, \(P\) must have a zero in each of the disjoint intervals containing their supports. Hence \(P\) has at least \(n\) distinct zeros, a contradiction.
\end{proof}

\section*{Acknowledgements}
I thank Harvey S. Reall and Christoph Kehle for helpful correspondence.
\section*{AI Declaration}
Large language models from OpenAI and Anthropic were used to improve the grammar and clarity of the manuscript. OpenAI's models were also used to develop the mathematical proofs. I take full responsibility for the mathematical results of this work.

\bibliographystyle{amsplain}
\bibliography{references}

\providecommand{\bysame}{\leavevmode\hbox to3em{\hrulefill}\thinspace}
\begin{thebibliography}{10}

\bibitem{aretakis2023kerr}
Stefanos Aretakis, Stefan Czimek, and Igor Rodnianski, \href{https://doi.org/10.1007/s00220-023-04800-y}{\emph{Characteristic
  gluing to the {Kerr} family and application to spacelike gluing}},
  Communications in Mathematical Physics \textbf{403} (2023), no.~1, 275--327.

\bibitem{aretakis2024linear}
\bysame, \href{https://doi.org/10.1007/s00023-023-01394-y}{\emph{The characteristic gluing problem for the {Einstein} vacuum
  equations: Linear and nonlinear analysis}}, Annales Henri Poincar\'e
  \textbf{25} (2024), no.~6, 3081--3205.

\bibitem{aretakis2025characteristic}
\bysame, \href{https://doi.org/10.1215/00127094-2024-0030}{\emph{The characteristic gluing problem for the {Einstein} equations
  and applications}}, Duke Mathematical Journal \textbf{174} (2025), no.~2,
  355--402.

\bibitem{bardeen1973four}
J.~M. Bardeen, B.~Carter, and S.~W. Hawking, \href{https://doi.org/10.1007/BF01645742}{\emph{The four laws of black hole
  mechanics}}, Communications in Mathematical Physics \textbf{31} (1973), no.~2,
  161--170.

\bibitem{breitenlohner1982stability}
Peter Breitenlohner and Daniel~Z. Freedman, \href{https://doi.org/10.1016/0003-4916(82)90116-6}{\emph{Stability in gauged extended
  supergravity}}, Annals of Physics \textbf{144} (1982), no.~2, 249--281.

\bibitem{chen2012spontaneous}
Chiang-Mei Chen, Sang~Pyo Kim, I-Chieh Lin, Jia-Rui Sun, and Ming-Fan Wu,
  \href{https://doi.org/10.1103/PhysRevD.85.124041}{\emph{Spontaneous pair production in {Reissner--Nordstr\"om} black holes}},
  Physical Review D \textbf{85} (2012), no.~12, Article~124041.

\bibitem{gadioux2025formation}
Maxime Gadioux, Harvey~S. Reall, and Jorge~E. Santos, \href{https://doi.org/10.1103/k4dn-j3s6}{\emph{Formation of
  extremal {Reissner--Nordstr\"om} black holes: Insights from numerics}},
  Physical Review D \textbf{113} (2026), no.~8, Article~084001.

\bibitem{hod2026mass}
Shahar Hod and Tsvi Piran, \href{https://arxiv.org/abs/2609.30170}{\emph{The third law of black hole thermodynamics and
  the mass-to-charge ratio of scalar fields}}, 2026, arXiv:2609.30170.

\bibitem{hod2026third}
\bysame, \href{https://arxiv.org/abs/2609.16127}{\emph{The third law of black hole thermodynamics: Quantum versus
  classical considerations}}, 2026, arXiv:2609.16127.

\bibitem{israel1986third}
W.~Israel, \href{https://doi.org/10.1103/PhysRevLett.57.397}{\emph{Third law of black-hole dynamics: A formulation and proof}},
  Physical Review Letters \textbf{57} (1986), no.~4, 397--399.

\bibitem{kehle2022gravitational}
Christoph Kehle and Ryan Unger, \href{https://doi.org/10.4171/JEMS/1591}{\emph{Gravitational collapse to extremal black
  holes and the third law of black hole thermodynamics}}, Journal of the
  European Mathematical Society (2025), published online first.

\bibitem{lee2026flexible}
Junwoo Lee, \href{https://arxiv.org/abs/2609.22518}{\emph{Flexible numerical characteristic gluing to extremal
  {Reissner--Nordstr\"om} black holes}}, 2026, arXiv:2609.22518.

\bibitem{pioline2005schwinger}
Boris Pioline and Jan Troost, \href{https://doi.org/10.1088/1126-6708/2005/03/043}{\emph{{Schwinger} pair production in {AdS}$_2$}},
  Journal of High Energy Physics \textbf{2005} (2005), no.~03, Article~043.

\bibitem{reall2024third}
Harvey~S. Reall, \href{https://doi.org/10.1103/PhysRevD.110.124059}{\emph{Third law of black hole mechanics for supersymmetric
  black holes and a quasilocal mass-charge inequality}}, Physical Review D
  \textbf{110} (2024), no.~12, Article~124059.

\bibitem{schneider2026chargebound}
Berend Schneider, \href{https://arxiv.org/abs/2608.23355}{\emph{Scalar charge bounds for extremal black hole
  formation}}, 2026, arXiv:2608.23355.

\end{thebibliography}
\end{document}